\documentclass[prl,a4paper,showpacs,twocolumn,superscriptaddress, longbibliography]{revtex4-2}

\usepackage{textcomp}
\usepackage{amssymb}
\usepackage{amsmath}
\usepackage{amsfonts}
\usepackage{graphicx}
\graphicspath{{Figures/}}
\usepackage{bm}
\usepackage{xcolor}
\usepackage{multirow}
\usepackage{hyperref}
\usepackage{mathrsfs}

\begin{document}

\title{Chirality-driven anomalous Hall effect in spintronic circuits: Theoretical prediction}

\author{E. S. Samuelsen}
\email{e.s.s.samuelsen@tudelft.nl}
\affiliation{Kavli Institute of Nanoscience, Delft University of Technology, 2628 CJ Delft, The Netherlands}

\author{Y. V. Nazarov}

\affiliation{Kavli Institute of Nanoscience, Delft University of Technology, 2628 CJ Delft, The Netherlands}

\begin{abstract}
    The chirality driven anomalous Hall effect conventionally manifests as a non-symmetric conductance tensor $\sigma_{\alpha\beta} \neq \sigma_{\beta\alpha}$ that arise from a chiral magnetic distribution and does not require spin-orbit coupling. Here we predict that it can also be realized as a non-symmetric transconductance $G_{ij} \neq G_{ji}$ in artificially manufactured spintronic circuits containing 3 or more ferromagnets with magnetization arranged in a non-coplanar configuration. We specifically consider three different setups, and by using a simple circuit theory obtain numerical and analytical results for relevant parameter regimes, demonstrating that the effect can be strong and so the ratio of symmetric to asymmetric conductance is of order unity.
\end{abstract}

\maketitle

The Hall effect~\cite{chienHallEffectIts1980} comes down to an anti-symmetric part of conductivity tensor, $\sigma^{(H)}_{\alpha\beta} = - \sigma^{(H)}_{\beta\alpha}$ and is detected in electric circuits as an asymmetric transconductance between two leads $i$ and $j$, $G_{ij} \ne G_{ji}$. This requires time-reversal symmetry breaking, commonly supplied by external magnetic field $B_\alpha$, $\sigma^{(H)}_{\alpha\beta} \propto \epsilon_{\alpha \beta \gamma} B^{\gamma}$.  For the anomalous Hall effect (AHE) the role of the magnetic field is played by spin polarization ${\bf M}$ in an (anti)ferromagnetic material. The AHE typically requires spin-orbit interaction: if the symmetry permits spin rotations in addition to spatial transformations, a spin vector ${\bf M}$ does not give rise to a spatial pseudovector.  A notable exception is the Chirality-Driven AHE (CDAHE), that has been predicted in \cite{yeBerryPhaseTheory1999},  experimentally verified in \cite{taguchiSpinChiralityBerry2001} and works without spin-orbit coupling. The CDAHE requires a quantity that is a scalar/pseudovector with respect to spin/spatial transformations. In most studies, it arises in a chiral spin polarization arrangement with three sublattices that are transformed into each other by $120^{\circ}$ rotations about the $z$ axis. The quantity is the scalar triple product of the sublattice magnetizations, $({\bf M}_1 \times {\bf M}_2) \cdot  {\bf M}_3$. Generally, one can associate
\begin{equation}
\sigma^{(H)}_{\alpha\beta} \propto \int_{\Omega} d {\bf r}
\ {\bf M}(\bf{r}) \cdot (\nabla_\alpha {\bf M}({\bf r}) \times  \nabla_\beta {\bf M}(\bf{r}) )
\end{equation}
where the integration is over the elementary cell, and $\bf{M}$ is the coordinate-dependent spin polarization. In Skyrmion lattices where $|{\bf M}| = {\rm const}$, $\sigma^{(H)}_{\alpha\beta}$ becomes topologically quantized~\cite{lerouxSkyrmionLatticeTopological2018}.
The CDAHE remains an active research field \cite{terasawaSignReversalNonmonotonicity2025, pengChiralitymodulatedAnomalousTransport2026, ohgataLargeAnomalousHall2026} despite the complex magnetic materials required and difficulties of experimental verification.

Nanostructures combining ferromagnetic (FM) and normal-metal (NM) materials at a scale shorter than the spin-relaxation display an interplay of electric and spin transport. The control of electric resistance by magnetic orientation in stacked multilayer FM-NM compounds, the giant magnetoresistance effect ~\cite{baibichGiantMagnetoresistance001Fe1988, binaschEnhancedMagnetoresistanceLayered1989}, gave rise to numerous industrial applications \cite{applications}, and started the development of modern spintronics.  Next milestone was the realization of more conrollable graphene-based nanostructures demonstrating the injection and detection of spin currents ~\cite{jedemaElectricalSpinInjection2001, tombrosElectronicSpinTransport2007}.

It was realized that FM-NM nanostructures at a scale bigger than the mean free path can be described with a simple finite-element circuit theory~\cite{brataasFiniteelementTheoryTransport2000} based on (approximate) conservation of spin and electric charge. The nanostructure is divided into \textit{nodes} characterized by a matrix voltage that represents accumulation of spin and charge. The nodes and terminals are connected by \textit{contacts}. In addition to two conductances $G_{\uparrow}, G_{\downarrow}$ for minority/majority spin, a FM-NM contact is characterized by a complex \textit{mixing conductance} $G_{\uparrow \downarrow}$ that is relevant in systems with non-colinear magnetization. The real part of the mixing conductance $\rm{Re}(G_{\uparrow \downarrow})$ describes relaxation of spin components orthogonal to the magnetization direction of the magnet and by unitarity is always present at conducting interfaces: $\rm{Re}(G_{\uparrow \downarrow}) \geq (G_\uparrow + G_{\downarrow})/2$. The imaginary part of the mixing conductance $\rm{Im}(G_{\uparrow \downarrow})$ accounts for precession of the electron spin around the FM magnetization axis as they are reflected to the NM. It was reported~\cite{xiaSpinTorquesFerromagnetic2002}, that typically $\rm{Im}(G_{\uparrow \downarrow}) \ll \rm{Re}(G_{\uparrow \downarrow})$. However, there are no fundamental restrictions on $\rm{Im}(G_{\uparrow \downarrow})$ and $\rm{Im}(G_{\uparrow \downarrow}) \gtrsim \rm{Re}(G_{\uparrow \downarrow})$ has been recently reported ~\cite{dubowikNonNegligibleImaginaryPart2020, gaoImpactInherentEnergy2023}. We also note that the FM side can be insulating, $G_{\uparrow}, G_{\downarrow} =0$ but still affect the transport via reflection due to $G_{\uparrow \downarrow}$.

In this Letter, we propose to realize the CDAHE in FM-NM nanostructures. It manifests itself as an asymmetric transconductance $\propto ({\bf M}_1 \times {\bf M}_2) \cdot  {\bf M}_3$, ${\bf M}_i$ being the spin polarizations of ferromagnents involved. As such, the CDAHE requires at least 3 ferromagnets and 3 electric terminals, either normal or ferromagnetic. We demonstrate that the CDAHE is generated by the imaginary mixing conductances at FM-NM contacts and can be big. The of the antisymmetric and symmetric transconductance can become of order $1$ provided $\rm{Im}(G_{\uparrow \downarrow}) \simeq \rm{Re}(G_{\uparrow \downarrow})$ and even approaches $1$ in special cases. As in materials, the CDAHE in the nanostructures does not require spin-orbit interaction which in this case is scrambled by scattering and manifest itself in spin relaxation only.

We investigate three different setups before we consider one special parameter regime in more detail. We use spin circuit theory to compute the transconductance $G_{ij}$ between the leads $i,j$ at various settings, and we characterize the CDAHE by the ratio of antisymmetric to symmetric transconductance
\begin{equation}
	r_{ij} \equiv \frac{G_{ij}-G_{ji}}{G_{ij}+G_{ji}}.
\end{equation}
In this Letter, we assume no spin relaxation within the nodes of the circuits: while it can be simply incorporated into theory by adding a 'leakage' spin current in the nodes~\cite{nazarovQuantumTransportIntroduction2009a}, it only reduces the magnitude of the CDAHE and is of no interest here. Although the same circuit theory can describe very different systems, we envisage the graphene-based setups ~\cite{jedemaElectricalSpinInjection2001, tombrosElectronicSpinTransport2007} as the most convenient experimental realizations of our findings.

\begin{figure}[t]
    \includegraphics[width=\columnwidth]{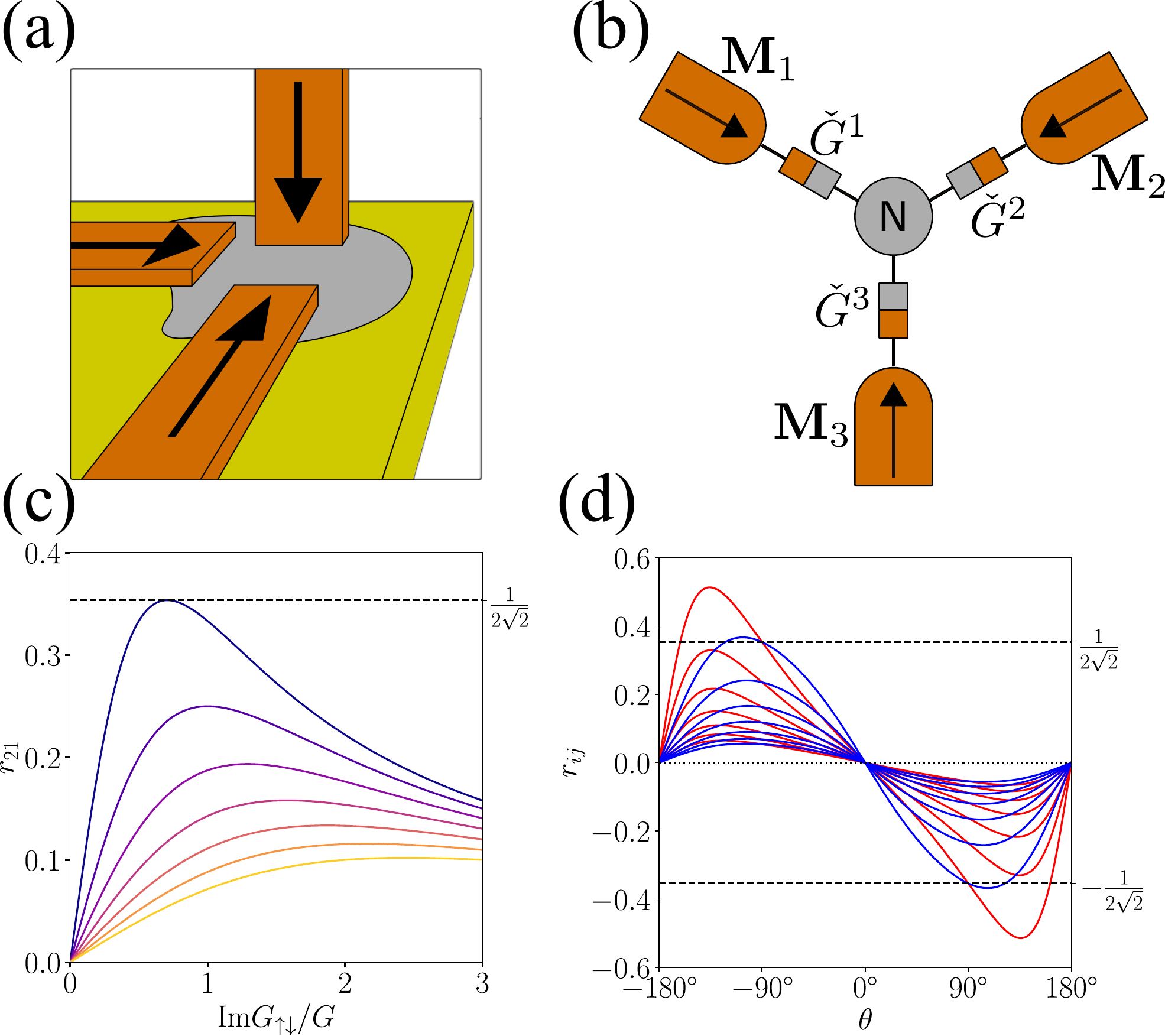}
	\caption{Setup A: all FM leads. (a) The sketch of the setup: three FM leads (brown) of non-coplanar magnetization (arrows) contact a graphene flake (grey) at an insulating substrate (olive). The third FM can be also planar provided a strong anisotropy keeps the magnetization $\perp$ to the plane.  (b) The  circuit representation of the setup. The FM terminals in brown and NM node in grey. (c) The strong CDAHE witness: The ratio of antisymmetric/symmetric transconductances $r_{21}$ vs $\rm{Im}G_{\uparrow \downarrow}/G$ for the symmetric setup, mutually orthogonal magnetizations, $P=1$, and $\rm{Re}G_{\uparrow \downarrow}/G$ linearly spaced in $[1/2, 2]$ (from dark to light curve). (d) Magnetization dependence of the ratios $r_{12}$ (red) and $r_{23}=r_{31}$ (blue) for the same set of $\rm{Re}G_{\uparrow \downarrow}/G$ as in (b), and ${\bf M}_{1,2} \perp {\bf M}_3$, while $\theta$ is the angle between ${\bf M}_{1}$ and ${\bf M}_{2}$  } \label{fig:A}
\end{figure}

{\it Setup A: FM leads connected to NM node}. A minimal CDAHE setup consists of 3 FM terminals with non-coplanar magnetization connected by a normal conductor of a resistance much smaller than the contact resistances, for instance by a graphene flake (see Fig. \ref{fig:A} (a)). In circuit theory the setup can be modelled with a single NM node connected to three FM terminals (Fig \ref{fig:A} (b)). The connectors between the leads and the node are characterized by the conductance matrices \cite{brataasFiniteelementTheoryTransport2000}
\begin{equation}
    \check{G}^{(i)} =
    \begin{pmatrix}
        G^{(i)}_\uparrow & G^{(i)}_{\uparrow \downarrow}\\
        G^{ (i)*}_{\uparrow \downarrow} & G^{(i)}_\downarrow
    \end{pmatrix},
\end{equation}
that relates the matrix current $\check{I}^{(i)}$ on the normal side of a contact and the matrix voltages $\check{V}_N, \check{V}_F^{(i)}$ on both sides
\begin{equation}
    \check{I}^{(i)}= \sum_{st} \check{G}^{(i)}_{st}\check{\mathcal{P}}^{(i)}_s ( \check{V}_N - \check{V}^{(i)}_F)\check{\mathcal{P}}^{(i)}_t.
\end{equation}
Here $\check{\mathcal{P}}^{(i)}_{1(2)} \equiv (1 \pm {\bf M}_i \cdot \boldsymbol{\sigma})/2$ projects onto the majority(minority) spin along the magnetization axis ${\bf M}_i$ ($|{\bf M}_i|=1$) of the ferromagnet. The conductance $G$ and polarization $P$  are defined as $G, GP \equiv G_\uparrow \pm G_\downarrow$. The trace of the matrix voltage (current) is simply the electric voltage (current), while the trace of the matrix with the corresponding $\sigma_\alpha$ gives spin accumulation (current)~\cite{brataasFiniteelementTheoryTransport2000}. The spin accumulation is
$\parallel {\bf M}$ in a FM node and is absent in terminals. From this, and the balance of electric and spin current in the node, one deduces $\check{V}_N$ and electric currents to all terminals. The relation between electric currents and voltages is linear and given by the transconductance matrix $G_{ij}$.

Let us start with the perturbative results: for this, we assume $\rm{Im}(G_{\uparrow \downarrow}^{(i)})/G^{(i)}, P^{(i)} \ll 1$, and minimal real mixing conductance $\rm{Re}(G^{(i)}_{\uparrow \downarrow}) =G^{(i)}/2$. The ratio $r_{21}$ reads~\cite{SupplementalMaterial}
\begin{align}
\label{eq:perturbative}
&r_{21} = ({\bf M}_1 \times {\bf M}_2) \cdot {\bf M}_3\frac{G^{(3)}}{G_\Sigma^2} C; \\
& G_\Sigma \equiv \sum_k G^{(k)}; \quad C \equiv \sum_{i\neq j\neq k} P^{(i)} \rm{Im} G^{(j)}_{\uparrow \downarrow} P^{(k)} . \nonumber
\end{align}
and other ratios are obtained by cyclic permutation of indices. This expression suggests a simple interpretation of the CDAHE: for ${i\neq j\neq k}$, a spin state of an electron coming from the lead $i$ is partially projected on ${\bf M}_i$, precesses by some angle $\gamma$ around ${\bf M}_j$ and has to be partially projected on ${\bf M}_k$ to end up in the lead $k$. The non-commutativity of spin operators ensures ${\rm Tr}[{\cal P}^{(i)} e^{i \gamma {\bf M}_j \cdot \boldsymbol{\sigma}} {\cal P}^{(k)}] \ne  {\rm Tr}[{\cal P}^{(k)} e^{i \gamma {\bf M}_j \cdot \boldsymbol{\sigma}} {\cal P}^{(i)}]$, which explains the non-symmetric transconductances.

Eq. \ref{eq:perturbative} implies the CDAHE becomes significant, $r_{ij} \simeq 1$, provided $P^{(i)} \simeq 1$ and $\rm{Im} G_{\uparrow \downarrow}\simeq G^{(i)}$. To illustrate this, we concentrate on a symmetric parameter choice $\check{G}^{(i)} = \check{G}$. We take $P=1$, mutually orthogonal ${\bf M}_i$ so that $r_{21}=r_{32} = r_{13}$, and plot $r_{21}$ versus $\rm{Im} G_{\uparrow \downarrow}$ for various $\rm{Re} G_{\uparrow \downarrow}$ (Fig \ref{fig:A} (c)). We observe that the CDAHE vanishes for both small and big $\rm{Im} G_{\uparrow \downarrow}/G$. The maximum $r_{12}=1/(2\sqrt{2})\approx 0.35$ (see~\cite{SupplementalMaterial} for the derivation) is achieved at $\rm{Re} G_{\uparrow \downarrow} = G/2$ and $\rm{Im} G_{\uparrow \downarrow} = G/\sqrt{2}$. The increase of $\rm{Re} G_{\uparrow \downarrow}$ at the scale of $G$ suppresses $r_{21}$.

To illustrate the effect of magnetization directions, in Fig \ref{fig:A} (d) we set ${\bf M}_{1,2} \perp {\bf M}_3$, and plot the ratios $r_{12}$ and $r_{23} = r_{31}$ versus the angle $\theta$ between ${\bf M}_{1}$ and ${\bf M}_{2}$ for various ${\rm Re} G_{\uparrow \downarrow}$. As expected, the ratios vanish for (anti)parallel configurations and flip the sign, conforming to the sign of $({\bf M}_1 \times {\bf M}_2) \cdot {\bf M}_3$. In contrast to the perturbative formula Eq. \eqref{eq:perturbative} which is maximum for orthogonal magnetization, we observe that for finite ${\rm Im} G_{\uparrow \downarrow}$ and $P$ the magnetization dependence is more complicated and the maximum of $r_{21}$  occur at non-orthogonal configuration.

\begin{figure}[t]
    \includegraphics[width=\columnwidth]{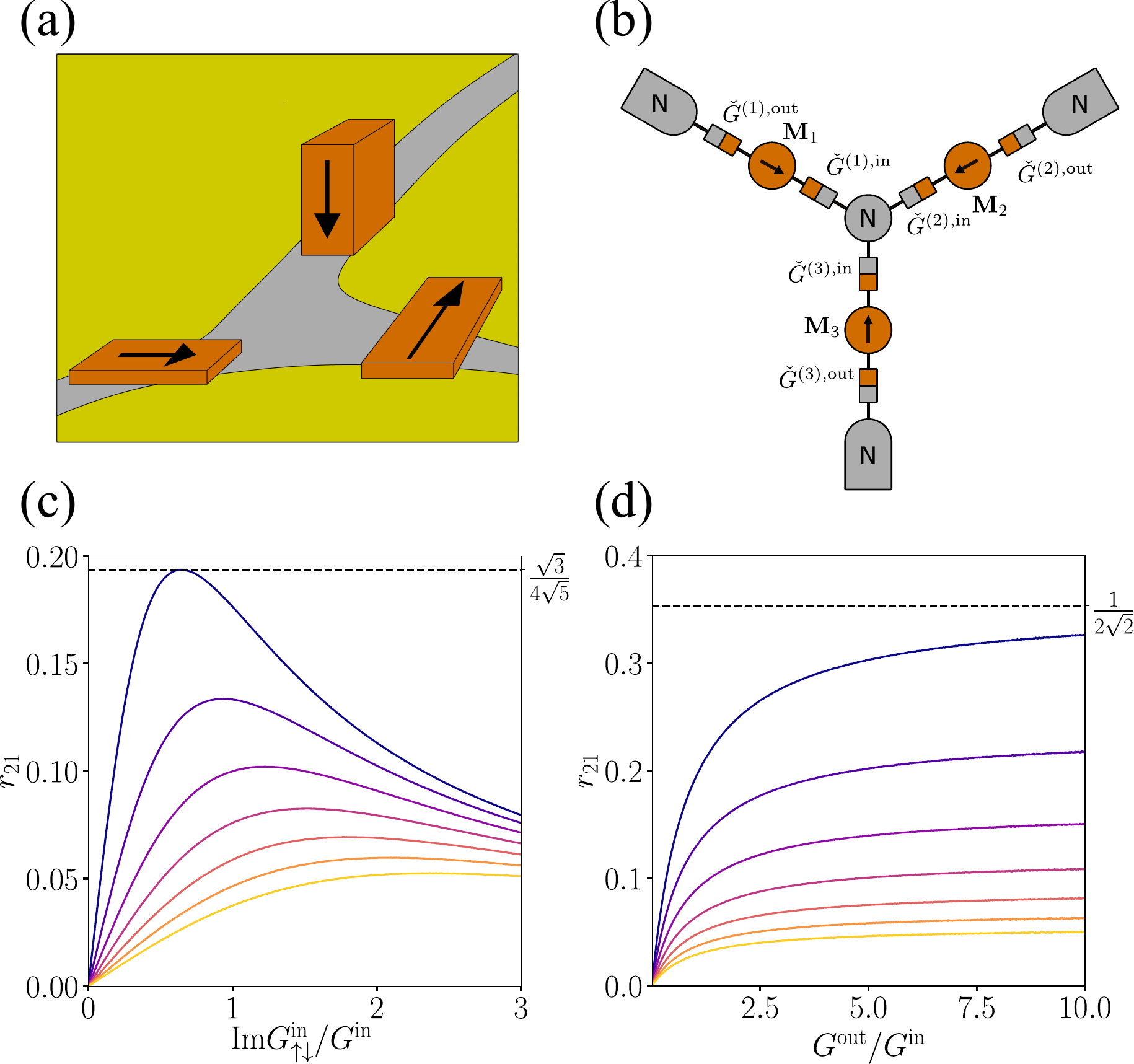}
	\caption{Setup B: NM leads connected FM nodes. (a) Sketch of the setup: a graphene flake (grey) forming 3 leads at an insulating substrate (olive) with three finite size ferromagnets on the top. (b) The circuit representation of the setup. (c-d) The ratio $r_{21}$ in the symmetric setup $\check{G}^{(i) {\rm in, out}}=\check{G}^{ {\rm in, out}}$ for linearly spaced ${\rm Re}G^{\text{in}}_{\uparrow \downarrow}/G^{\text{in}} \in [1/2, 2]$ (dark to bright), mutually orthogonal magnetizations, and $P^{\text{in}}=P^{ \text{out}}=1$. (c) $r_{21}$ vs ${\rm Im}G^{\text{in}}_{\uparrow \downarrow}/G^{\text{in}}$ for $G^{\text{in}}= G^{ \text{out}}$. (d) $r_{21}$ vs $G^{\mathrm{out}} / G^{\text{in}}$ for ${\rm Im}G^{\text{in}}_{\uparrow \downarrow}/G^{\text{in}} = 1/\sqrt{2}$. } \label{fig:B}
\end{figure}

{\it Setup B: NM leads connected to FM nodes}. One does not need FM leads to observe the CDAHE: to stress this, we consider a setup in Fig. \ref{fig:B} (a) where all leads are normal. The ferromagnets are of finite size and placed on top of the normal metal flake. Assuming the inner resistance of the ferromagnets to be smaller than interface resistances, we regard them as {\it nodes} so that the setup is represented by the finite element model shown in Fig. \ref{fig:B} (b).

 There are $2$ matrix connectors $\check{G}^{(i), \text{in}}, \check{G}^{(i), \text{out}}$ in each arm of the circuit. The off-diagonal conductances $\check{G}^{(i), \text{out}}_{\uparrow \downarrow}$ are irrelevant since the magnetic node projects the spin current on the direction of magnetization. With this, the setup $B$ is equvalent to setup $A$ with $G^{(i)}_{\uparrow \downarrow}=G^{(i), \text{in}}_{\uparrow \downarrow}$ and the spin-dependent resistances obtained from the Ohm's law:
 $R^{(i)}_{\uparrow, \downarrow} = R^{(i), \text{in}}_{\uparrow, \downarrow} + R^{(i), \text{out}}_{\uparrow, \downarrow}$.

Therefore in the limit  $G^{(i), \text{out}}_{\uparrow, \downarrow} \gg G^{(i), \text{in}}_{\uparrow, \downarrow}$ the FM nodes function precisely like the FM leads, and setup B is equivalent to setup A.
To illustrate, in Fig \ref{fig:B} (c), we show $r_{21}$ at the same parameters as for Fig. \ref{fig:A} (c), but  at $G_{\rm out} = G_{\rm in}$. We see that the plots are very similar except a reduction $\simeq 60 \%$ in the overall scale (the maximum $r_{21}= \sqrt{3}/(4\sqrt{5}) \approx 0.19$~\cite{SupplementalMaterial}). To present more detail, in Fig. \ref{fig:B} (d) we plot $r_{21}$ versus the ratio of $G^{\text{out}}/G^{\text{in}}$ fixing ${\rm Im}G^{\text{in}}_{\uparrow \downarrow}/G^{\text{in}} = 1/\sqrt{2}$ and keeping all other parameters the same. We observe that at large $G^{\text{out}}/G^{\text{in}}$,  $r_{21}$ monotonously approach their asymptotic values given in Fig. \ref{fig:A} (c).
In the opposite limit, $r_{21} \simeq G^{\text{in}}/G^{\text{out}} \ll 1$. This is not quite intuitive: one may think that transconductances $\simeq G^{\text{in}}$ can still be significantly asymmetric provided the node represents all 3 magnetizations. To exclude the possibility that this smallness comes about from an oversimplified model, we have sophisticated the setup B by adding more nodes and connectors into the inner part~\cite{SupplementalMaterial}. In all cases explored, $r_{21} \simeq G^{\text{in}}/G^{\text{out}} \ll 1$ in this limit.

\begin{figure}[t]
    \includegraphics[width=\columnwidth]{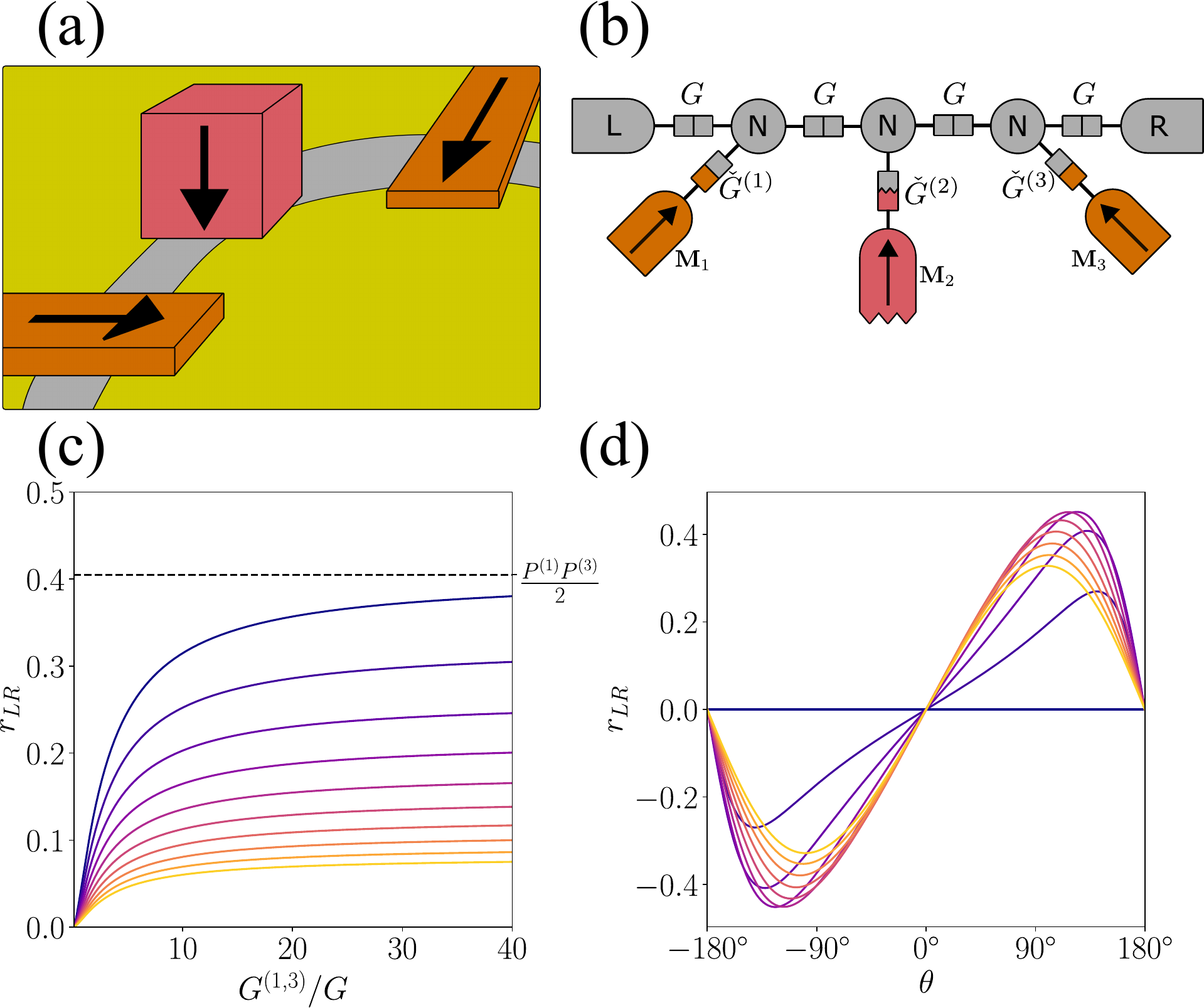}
	\caption{Setup C: (a) Sketch of the setup: A long graphene flake (grey) at an insulating substrate (olive) is coupled to two FM leads and a piece of FM insulator(pink). (b) The circuit representation of the setup. The insulating terminal ($G^{(2)}=0$) is denoted with jagged lines. (c-d) The ratio $r_{LR}$ of symmetric to antisymmetric conductance between the NM terminals in the symmetric setup with $\check{G}^{(1)}=\check{G}^{(3)}$ and $P^{(1, 3)}=0.9$. (c) $r_{LR}$ vs $G^{(1, 3)}/G$ for $G^{(1,3)}_{\uparrow \downarrow} = G^{(1,3)}/2$, ${\rm Im} G^{(2)}_{\uparrow \downarrow}=G$, ${\rm Re} G^{(2)}_{\uparrow \downarrow}/G$ linearly spaced  $\in [0, 2]$ (dark to bright) and mutually orthogonal magnetizations. The dashed line shows the analytical saturation value for ${\rm Re} G^{(2)}_{\uparrow \downarrow} =0$ and large $G^{(1,3)}$. (d) $r_{LR}$ vs the angle $\theta$ between ${\mathbf M}_1$ and ${\mathbf M}_3$ ( ${\bf M}_{1,2} \perp {\mathbf M}_2$). Large $G^{(1)}=G^{(3)}$ limit, $G^{(1,3)}_{\uparrow \downarrow} = G^{(1,3)}/2$, we fix ${\rm Re} G^{(2)}_{\uparrow \downarrow} =0$, and the ratio ${\rm Im} G^{(2)}_{\uparrow \downarrow}/G$ is linearly spaced $ \in [0, 2]$ (dark to bright).} \label{fig:C}
\end{figure}

{\it Setup C: insulating FM terminal.}
As noted in the introduction, the ferromagnetic terminals can be {\it insulating}: $G_{\uparrow,\downarrow} =0$. Physically, it is realized by bringing a ferromagentic insulator in contact with the normal metal.
The presence of an insulating FM terminal still affects the transport and other electronic properties in the normal metal and can be described with $G_{\uparrow \downarrow}$ (see \cite{Daniel2002} for superconducting applications). Alternatively an antiferromagnetic insulator can be used instead if the penetration depth is limited to a single magnetized layer.

A possible use of insulating terminals is to achieve high
values of the ratios $\rm{Im}(G_{\uparrow \downarrow})/G$ not restricted by the conductance of the ferromagnet interface, and therefore a strong CDAHE. The simplest idea would be to modify setup B replacing the FM nodes with insulating terminals. This does not work: the precession induced by the insulating terminals is not detected in electric transport. One needs conducting FM for this. Moreover, a single conducting FM terminal in a circuit  does not suffice as well: the precession is not detected. After some tinkering, we come up with the setup shown in Fig. \ref{fig:C} (a). It comprises two NM terminals, two conducting FM terminals, and another insulating FM terminal (in pink). It can modelled by the circuit in Fig \ref{fig:C} (b).

An interesting limit is that of large normal resistances, $G \ll G^{(1,3)}$. In this case, the electric current mainly flows from $L$  to $1$ and from $R$ to $3$. However, the small fraction going from $L$ to $R$ is strongly affected by the precession induced by the insulating terminal $2$. The perturbative result
for the ratio $r_{LR}$ of transconductances between the NM terminals in this limit reads~\cite{SupplementalMaterial}

\begin{align}
	 r_{LR} &= \frac{G P^{(1)} P^{(3)} {\rm Im}(G^{(2)}_{\uparrow \downarrow}) }{(G + {\rm Re}(G^{(2)}_{\uparrow \downarrow}))^2 } ({\mathbf M}_{1} \times {\mathbf M}_{2}) \cdot {\mathbf M}_{3},
\end{align}
suggesting a strong CDAHE at $P^{(1, 3)} \simeq 1$ and ${\rm Im}G^{(2)}_{\uparrow \downarrow} \simeq {G}, {\rm Re}G^{(2)}_{\uparrow \downarrow}$. For small ${\rm Re}G^{(2)}_{\uparrow \downarrow}\lesssim {\rm Im}G^{(2)}_{\uparrow \downarrow}$ the latter requirement can be achieved for any ${\rm Im}G^{(2)}_{\uparrow \downarrow}$ provided $G$ is tuned to be sufficiently small.

 We illustrate the strong CDAHE in Fig \ref{fig:C} (c), plotting the ratio $r_{LR}$ versus $G^{(1)}/G=G^{(3)}/G$ for various ${\rm Re} G^{(2)}_{\uparrow \downarrow}/G$ and orthogonal magnetization configuration. In the limit of $G^{(1, 3)}\gg G$ the ratios indeed saturates at values $\simeq 1$, its maximum approaching $P^{(1)}P^{(3)}/2$~\cite{SupplementalMaterial} at ${\rm Re} G^{(2)}_{\uparrow \downarrow} = 0$. In Fig. \ref{fig:C} (d) we illustrate both the magnetization dependence and the scaling with ${\rm Im}G^{(2)}_{\uparrow \downarrow}/G$. We plot the ratio $r_{LR}$ vs the angle between ${\mathbf M}_1$ and ${\mathbf M}_3$, ${\bf M}_{1,3} \perp {\mathbf M}_2$. We see that both the position and magnitude of the $r_{LR}$ peak is affected by ${\rm Im}G^{(2)}_{\uparrow \downarrow}$. The CDAHE is suppressed for both small and large ${\rm Im}G^{(2)}_{\uparrow \downarrow}/G$,
the maximum is achieved at  ${\rm Im}G^{(2)}_{\uparrow \downarrow} \approx 0.7 G$

\begin{figure}[t]
\includegraphics[width=\columnwidth]{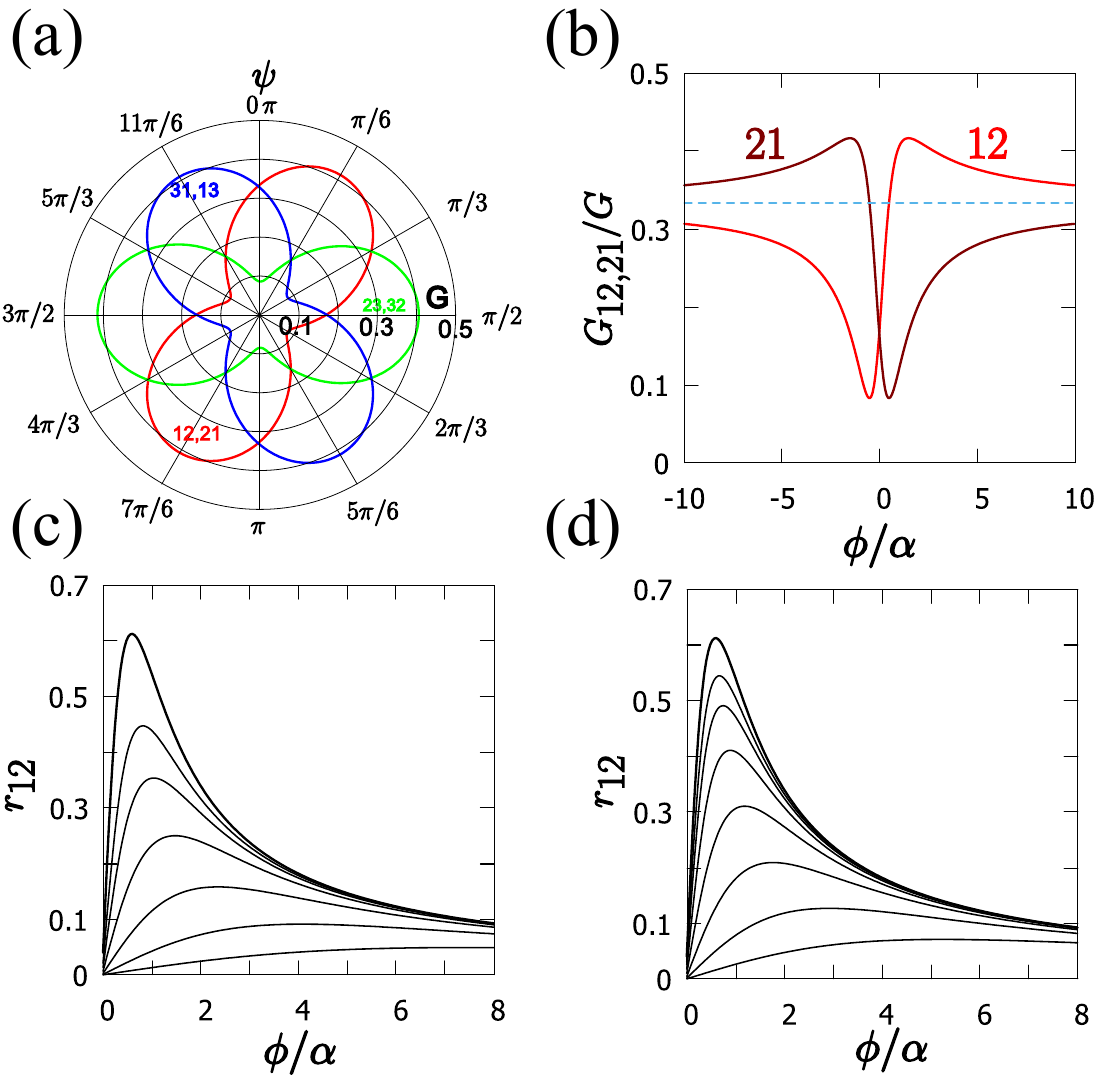}
    \caption{The singularity point in symmetric setup A, ${\bf M}_1 = [0,0,1]$, ${\bf M}_{2,3} = [\pm\sqrt{3},0,1]/2$.  Its vicinity can be parametrised with three small angles $\chi,\mu,\phi$, such that $\delta{\bf M}_{2,3} = [\pm \sqrt{3}\chi -\mu, \sqrt{3}\phi , \chi \pm \sqrt{3} \mu ]/2$. (a) The transconductances beyond the core depend on the direction the point is approached from. Polar plot of $G_{ij}/G=G_{ji}/G$ vs $\psi$ for $\phi=0$, $\tan\psi = \chi/\mu$, and $i,j$ as indicated by the colors. (b) Trasconductances within the core versus $\phi$ ($\chi=\mu=0$, so that $G_{23}=G_{31}=G_{12}$). Maximum ratio $r=0.61$ is achieved for $\phi=0.59 \alpha$. (c) Suppression of singular CDAHE by ${\rm Re} G_{\uparrow\downarrow}$ (${\rm Re} G_{\uparrow\downarrow} = G(0.5 + 0, 0.25, 0.5, 1, 2, 4, 8])$ from upper to lower curve). (d) Suppression of singular CDAHE by finite node resistance ($R_N G = \alpha^{2} [0, 1/8, 1/4, 1/2, 1, 2, 4, 8]$ from  upper to lower curve).}\label{fig:singularity}
\end{figure}

{\it Singularities}. Let us address a parameter regime which may look exotic but is interesting because the trasconductance is sensitive to very small changes of magnetization and in one case the maximum possible AHE with the ratio $r_{ij} \to 1$ is realized. Let us get back to setup A (Fig. \ref{fig:A} (a)) and assume $ {\rm Im} G^{(i)}_{\uparrow \downarrow} \gg G^{(i)}_{\uparrow, \downarrow}, {\rm Re}G^{(i)}_{\uparrow \downarrow}$. In this case, the CDAHE is strongly suppressed in the whole 3d space of magnetizations except the special points where the effective precession field cancels:
\begin{align}
\sum_{i=1}^3{\rm Im} G_{\uparrow \downarrow}^{(i)} {\bf M}_i =0.
\end{align}
We illustrate this in Fig. \ref{fig:singularity} with a symmetric setup ($\check{G}^{(i)}=\check{G}$) where the point corresponds to ${\bf M}_{1-3}$ in the vertices of a flat equilateral triangle.
Generally, these points house non-removable discontinuity singularities: the value of the transconductances in the vicinity of a point depend on the direction the point is approached from (Fig. \ref{fig:singularity} a).  Let us introduce a small dimensionless scale $\alpha \equiv G/{\rm Im} G_{\uparrow \downarrow}$.
The continuity is restored within a small  {\it core} at angular distances $\simeq \alpha$ from the singularity. Remarkably, the CDAHE ratio achieves the values $r \simeq 1$ in the core dropping to 0 beyond it (Fig. \ref{fig:singularity} b).  This is especially striking for 3 terminals since the 3 magnetization vectors are coplanar at the singularity points, so $r \simeq 1$ is achieved at $({\bf M}_1 \times {\bf M}_2) \cdot  {\bf M}_3 \simeq \alpha$.

For the symmetric setup of Fig. \ref{fig:singularity} and $P=1$ the maximum ratio is $r=0.61$ is achieved at $\phi = 0.59 \alpha$.
The CDAHE peak near the core is rather fragile and is strongly suppressed by ${\rm Re}G_{\uparrow \downarrow} \simeq G$ (see Fig. \ref{fig:singularity} (c)). The circuit model for setup A (Fig. \ref{fig:A} (b)) implies zero resistance of the NM node. To account for finite resistance, we separate the node into 3 NM nodes connected by conductances $G_N$ and demonstrate that the CDAHE peak is suppressed by very small resistance $R_N \equiv 1/G_N \simeq \alpha^2/G$ (see Fig. \ref{fig:singularity} (d)).

The maximum possible $|r_{12}|=1$ is achieved for a singularity in a special asymmetric setup where ${\rm Im} G^{(1)}_{\uparrow \downarrow} = {\rm Im} G^{(2)}_{\uparrow \downarrow} \gg G, {\rm Re} G^{(1, 2)}_{\uparrow \downarrow}$ and ${\rm Im} G^{(3)}_{\uparrow \downarrow} =0$. The singular subspace corresponds to antiparallel ${\bf M}_{1,2}$ and arbitrary orientation of ${\bf M}_3$. To illustrate the CDAHE in the vicinity of the subspace with an analytical formula, we set $P^{(1-3)}=1, G^{(1-3)} = G$, ${\rm Re}G^{(i)}_{\uparrow \downarrow}=G^{(i)}/2$, ${\bf M}_3 \parallel {\bf M}_1 \times {\bf M}_2$, and permit a slight misalignment of ${\bf M}_{1,2}$ so that $ \delta \equiv ({\bf M}_1 \times {\bf M}_2) \cdot {\bf M}_3  \ll 1$. In this case~\cite{SupplementalMaterial}
\begin{align}
G_{12,21} = \frac{G}{3} \frac{(\alpha \mp \delta)^2}{\delta^2 + 8\alpha^2}; \quad r_{21} = \frac{2 \delta \alpha}{\alpha^2+\delta^2}.
\end{align}
There is no CDAHE at $\delta =0$ where $G_{12} = G_{21} = G/24$, while at a small angle $\delta = \alpha$, $G_{12}$ vanishes, resulting in the maximum $r_{21}=1$. It is worth mentioning that $G_{12}$ reaches zero for arbitrary $G^{(1-3)}$ and minimal ${\rm Re}G^{(i)}_{\uparrow \downarrow}=G^{(i)}/2$, at some other small angle in the vicinity of the singularity. As for any other singularity, this CDAHE peak is suppressed by ${\rm Re}G_{\uparrow \downarrow} \simeq G$ and $1/G_N \simeq \alpha^2/G$.

{\it Conclusion}. Here we predicted the CDAHE in spintronic circuits: an AHE that does not require spin-orbit coupling, but instead is produced by the non-coplanar magnetizations of 3 (or more) ferromagnets. We considered 3 possible setups to demonstrate that the CDAHE persists not only as a perturbation: it can be strong ($r_{ij} \simeq 1$) in wide parameter regions. We have identified singularities in a special parameter regime where the strong CDAHE can be produced by a small misalignment of magnetizations and can even reach the maximum possible value $r_{ij}=1$. We hope that our results will stimulate experimental verification and exploration of the effect. Graphene-based spintronic devices seem the most promising for these activities.

\begin{acknowledgments}
We acknowledge crucially useful discussions with M. Zhitomirsky and G. E. W. Bauer. This research is funded by Delft University of Technology.
\end{acknowledgments}

Code and data to reproduce the figures in this manuscript are available at Zenodo~\cite{samuelsenCodeGenerateFigures2026}.

\bibliography{main}

\end{document}

\title{Supplementary material for: 'Chirality-driven anomalous Hall effect in spintronic circuits: Theoretical prediction'}

\author{E. S. Samuelsen}

\affiliation{Kavli Institute of Nanoscience, Delft University of Technology, 2628 CJ Delft, The Netherlands}

\author{Y. V. Nazarov}

\affiliation{Kavli Institute of Nanoscience, Delft University of Technology, 2628 CJ Delft, The Netherlands}

\maketitle

\section{Overview}
In this supplement we obtain analytical expressions for the transconductance matrices $G_{ij}$ for the different setups considered in the main text. In particular, we are interested in the ratio of symmetric to asymmetric conductance which we denote by $r_{ij}$,
\begin{equation}
	r_{ij} \equiv \frac{G_{ij} - G_{ji}}{G_{ij} + G_{ji}}.
\end{equation}
The transconductances are obtained as a matrix inverse, and while not analytically difficult, the general expressions can quickly become unwieldy. For this reason we focus on limits and parameter regimes where we can obtain simple analytical expressions for the ratio, corresponding to results given in the main text. In the next section we introduce the ingredients we require from the finite element theory of spintronic circuits~\cite{brataasFiniteelementTheoryTransport2000}. In the following three sections we consider respectively setup: $A$, $B$, and $C$ from the main text.

\section{Introduction to notation and finite element theory of spintronic circuits}

In the finite element theory, spintronic circuits are modelled as a collection of: nodes, leads, and connectors.

\subsubsection{Nodes}

The nodes can be of either normal-metal (NM) type of ferromagnetic (FM), characterized by a magnetization direction ${\mathbf M}$. The nodes carry a $2\times 2$ matrix voltage $\check{V}$. The trace corresponds to the electric voltage, while the projection on the Pauli spin matrices $\check{\sigma}_\alpha$ ($\alpha \in \{1, 2, 3\}$) corresponds to spin accumulation. In the following we denote the scalar voltage with $V$ and the spin accumulation with ${\mathbf V}_\alpha$:
\begin{equation}\label{eq:voltage_decomposed}
	\check{V} \equiv V + \sum_{\alpha} {\mathbf V}_\alpha \sigma_\alpha.
\end{equation}
The nodes that are of FM type are restricted to only carry spin projected along the node magnetization axis ${\mathbf M}$.

\subsubsection{Leads}
The leads can be of either NM or FM type, but are assumed to only carry an electric (scalar) voltage.

\subsubsection{Connectors}

The connectors couple together two different nodes/leads. In the setups we consider, we only have connectors between wither FM and NM elements, or NM and NM, so we focus on these situations. The connectors between FM and NM elements are characterized by a $2\times 2$ conductance matrix $\check{G}$ and carry a $2\times 2$ matrix current $\check{I}$ on the NM side of the connector going from the element with voltage $\check{V}_1$ to the element with voltage $\check{V}_2$:
\begin{equation}\label{eq:current_general}
	\check{I} = \sum_{st} \check{G}_{st} \check{\mathcal{P}}_s (
	\check{V}_1-\check{V}_2) \check{\mathcal{P}}_t,
\end{equation}
where
\begin{equation}
	\check{\mathcal{P}}_{s} = \frac{1}{2}\Bigl(1 -(-1)^{s} \sum_\alpha{\mathbf M}_\alpha  \check{\sigma}_\alpha  \Bigr),
\end{equation}
projects on the majority/minority spin along the magnetization ${\mathbf M}$ of the FM side of the connector. The diagonal components of the conductance matrix $\check{G}$ are the conductance in majority/minority spin channels $G_{\uparrow, \downarrow}$, while the off diagonal is the complex mixing conductance $G_{\uparrow \downarrow}$
\begin{equation}
	\check{G} \equiv
	\begin{pmatrix}
		G_{\uparrow} & G_{\uparrow \downarrow}\\
		G_{\uparrow \downarrow}^* & G_{\downarrow}
	\end{pmatrix}.
\end{equation}
In the following we also denote the diagonal components in terms of conductance $G\equiv G_{\uparrow}+G_{\downarrow}$ and polarization $P\equiv (G_{\uparrow}-G_{\downarrow})/G$. The components of the conductance matrix are restricted by $G\geq 0$ and ${\rm Re}(G_{\uparrow \downarrow}) \geq G/2$.

Similar to the matrix voltage, we use the following notation to seperate the scalar and spin current
\begin{align}\label{eq:current_decomposed}
	\check{I} &\equiv \frac{1}{2}(I  + \sum_{\alpha} {\mathbf I}_\alpha \check{\sigma}_\alpha).
\end{align}

The connector between two NM elements with matrix voltages $\check{V}_{1, 2}$ is only characterized by a scalar conductance $G$ and carry a matrix current $\check{I} = G(\check{V}_{1}-\check{V}_2)/2 $ where the factor of $2$ is due to the fact that the electric current is given by the trace.

\subsubsection{Solving for the conductance matrix}
The circuits are solved by using conservation of the full matrix current going into each NM node. At the FM nodes we use conservation of the current projected along the magnetization axis and require the node voltage to only have a finite spin projection along the magnetization axis. That is $\check{\mathcal{P}}_s \check{V} \check{\mathcal{P}}_t=0$ for $s\neq t$ where $\check{\mathcal{P}}$ projects along the magnetizaiton axis of the FM node with voltage $\check{V}$.

Then we can obtain the conductance matrix, which is defined by the relationship between the voltage $V_j$ of lead $j$ and the current $I_i$ into lead $i$:
\begin{equation}
	I_i = \sum_j G_{ij} V_j.
\end{equation}

\section{Setup A: Derivation of the transconductance matrix}

\begin{figure}[t]
    \centering
    \includegraphics[width=0.4\textwidth]{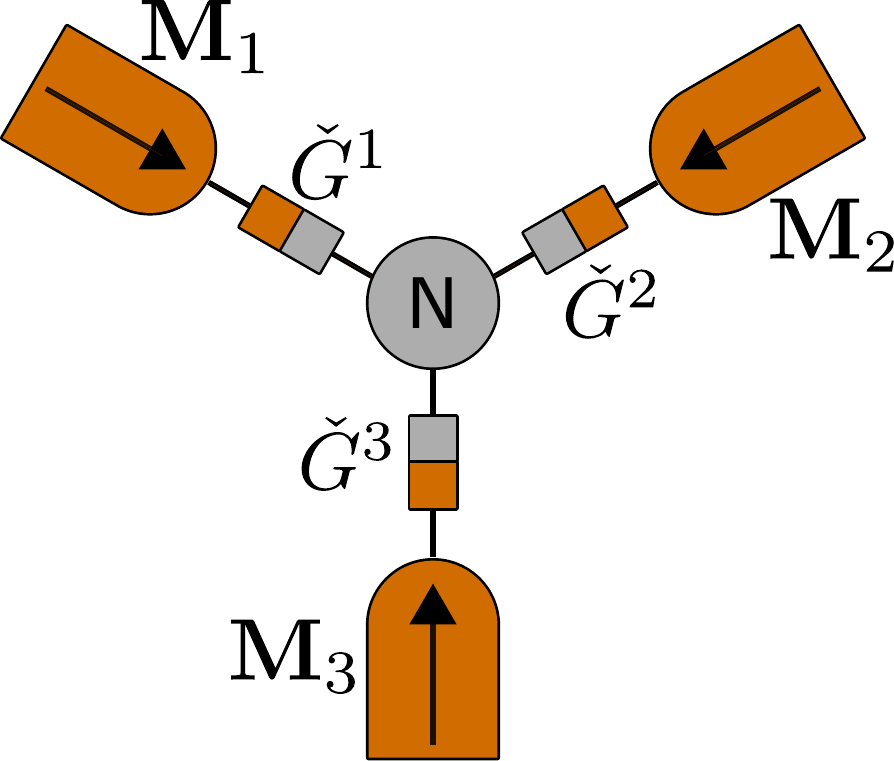}
    \caption{Setup A: Three FM leads (brown) with magnetization ${\mathbf M}^{(i)}$ are coupled do a NM node (grey) through connectors $\check{G}^{(i)}$.}
    \label{fig:setup_a}
\end{figure}

We consider the circuit shown in Fig. \ref{fig:setup_a}, where we denote the voltage of the central node by $\check{V}^N$, the lead voltages by $V^{(i)}$, and the current into lead $i$ by $\check{I}^{(i)}$. The current going into connector $(i)$ from the central node is
\begin{equation}\label{eq:i_setup_a}
	\check{I}^{(i)} = \sum_{st} \check{G}^{(i)}_{st} \check{\mathcal{P}}_s^{(i)} (\check{V}^N-
	V^{(i)}) \check{\mathcal{P}}_t^{(i)}.
\end{equation}
It is convenient to decompose the currents and voltages in electric and spin parts (see Eqs. \eqref{eq:voltage_decomposed} and \eqref{eq:current_decomposed}) in order to write the current-voltage relationship as

\begin{align}
	I^{(i)} & = G^{(i)} \Bigl(V^N -V^{(i)}+ P^{(i)}  {\mathbf V}^N \cdot {\mathbf M}^{(i)}  \Bigr),\\
	{\mathbf I}_\alpha^{(i)} &\equiv G^{(i)} P^{(i)} {\mathbf M}^{(i)}_\alpha  (V^N - V^{(i)}) + \sum_\beta K_{\alpha \beta}^{(i)} {\mathbf V}^N_\beta,
\end{align}
where
\begin{align}
	K_{\alpha \beta}^{(i)} &=  2\delta_{\alpha \beta}{\rm Re}(G^{(i)}_{\uparrow \downarrow}) + \Bigl(G^{(i)} - 2{\rm Re}(G^{(i)}_{\uparrow \downarrow})\Bigr) {\mathbf M}^{(i)}_\alpha {\mathbf M}^{(i)}_\beta + 2{\rm Im}(G^{(i)}_{\uparrow \downarrow}) \sum_{\gamma} \epsilon_{\alpha \beta \gamma} {\mathbf M}^{(i)}_\gamma,
\end{align}
where $\epsilon_{\alpha \beta \gamma}$ is the Levi-Civita symbol.
By using conservation of the spin current at the central node $\sum_i {\mathbf I}_\alpha^{(i)} =0$ we have
\begin{align}
	\sum_\beta K_{\alpha \beta}^{(\Sigma)} {\mathbf V}^N_\beta &= \sum_i (V^{(i)} - V^N) G^{(i)} P^{(i)} {\mathbf M}^{(i)}_\alpha,
\end{align}
where we use the convention that the index $\Sigma$ means the index is summed over
\begin{equation}
	K_{\alpha \beta}^{(\Sigma)} \equiv \sum_i K^{(i)}_{\alpha \beta}.
\end{equation}
We solve for the node spin accumulation ${\mathbf V}^N_\alpha$
\begin{align}
	   {\mathbf V}^N_\alpha&= \sum_{i\beta} [K^{(\Sigma)}]^{-1}_{\alpha \beta} {\mathbf M}_\beta^{(i)} (V^{(i)} - V^N)   G^{(i)} P^{(i)}
\end{align}
Let us insert this in the expression for the electric current $I^{(i)}$,
\begin{align}
	I^{(i)} &=  \sum_\beta \Lambda_{ij}  (V^{(j)}- V^N),
\end{align}
where
\begin{equation}\label{eq:Lambda}
	\Lambda_{ij} \equiv -G^{(i)} \delta_{ij} +  \sum_{\alpha \beta} G^{(i)} P^{(i)}  {\mathbf M}^{(i)}_\alpha  [K^{(\Sigma)}]^{-1}_{\alpha \beta} {\mathbf M}^{(j)}_\beta G^{(j)} P^{(j)}.
\end{equation}
By using conservation of the electric current $\sum_i I^{(i)}=0$ we can solve for the node voltage $V^N$ in order to obtain the transconductance matrix
\begin{equation}\label{eq:sigma}
    G_{ij} = \Lambda_{ij} - \frac{ \Lambda_{i \Sigma} \Lambda_{\Sigma j} }{\Lambda_{\Sigma \Sigma}}.
\end{equation}

The matrix inverse $[K^{(\Sigma)}]^{-1}$ becomes particularily simple in the two limits of orthogonal magnetization or minimal real mixing ${\rm Re}(G^{(i)}_{\uparrow \downarrow}) = G^{(i)}/2$, which we consider in the following.
\subsection{Orthogonal magnetization}
If the three magnetization vectors ${\mathbf M}^{(i)}$ are mutually orthogonal we can, up to a permutation corresponding to the chirality, choose a basis where ${\mathbf M}^{(i)}_\alpha = \delta_{i \alpha}$ to obtain
\begin{equation}
	\Lambda_{ij} \equiv -G^{(i)} \delta_{ij} +   G^{(i)} P^{(i)}  [K^{(\Sigma)}]^{-1}_{ij} G^{(j)} P^{(j)},
\end{equation}
where
\begin{align}
	K_{ij}^{(\Sigma)} &=  \Bigl(G^{(i)}+2{\rm Re}(G^{(\Sigma)}_{\uparrow \downarrow}-G^{(i)}_{\uparrow \downarrow})\Bigr) \delta_{ij} +  s\sum_{k} \epsilon_{ijk} 2 {\rm Im}(G^{(k)}_{\uparrow \downarrow}),
\end{align}
and $s \equiv ({\mathbf M}^{(1)}\times {\mathbf M}^{(2)}) \cdot {\mathbf M}^{(3)}$ gives the sign of the chirality. Let us introduce a new set of parameters
\begin{align}
	\tilde{G}^{(i)} &\equiv G^{(i)}+2{\rm Re}(G^{(\Sigma)}_{\uparrow \downarrow}-G^{(i)}_{\uparrow \downarrow}) \geq G^{(\Sigma)},\\
	\tilde{I}^{(i)} &\equiv \sqrt{\frac{\tilde{G}^{(i)}}{\tilde{G}^{(1)}\tilde{G}^{(2)}\tilde{G}^{(3)}}} 2 {\rm Im}(G^{(i)}_{\uparrow \downarrow}),
\end{align}
so
\begin{align}
	K_{ij}^{(\Sigma)} &=  \sqrt{\tilde{G}_i} \tilde{K}_{ij}\sqrt{\tilde{G}_j},
\end{align}
where
\begin{equation}
	\tilde{K}_{ij}=\delta_{ij} + s\sum_k \epsilon_{ijk} \tilde{I}_k.
\end{equation}
Now
\begin{equation}
	\Lambda_{ij} \equiv \sqrt{G^{(i)}}\Bigl(- \delta_{ij} +   \tilde{P}^{(i)}  \tilde{K}^{-1}_{ij} \tilde{P}^{(j)}\Bigr)\sqrt{G^{(j)}},
\end{equation}
where
\begin{align}
    \tilde{P}^{(i)} &\equiv \sqrt{\frac{G^{(i)} }{\tilde{G}^{(i)}}} P^{(i)},
\end{align}
and
\begin{equation}
	\tilde{K}^{-1}_{ij} =
	\frac{1}{\det(\tilde{K})}
	(\delta_{ij} + \tilde{I}_{i}\tilde{I}_{j} - s\sum_k \epsilon_{ijk} \tilde{I}_{k}).
\end{equation}
\subsubsection{Specializing to the symmetric setup}
Let us specialize to a symmetric setup, where $\check{G}^{(i)}\equiv \check{G}$. Now
\begin{equation}
	\Lambda_{ij} \equiv G \Bigl(- \delta_{ij} +    \frac{\tilde{P}^2}{1 + 3 \tilde{I}^2}
	(\delta_{ij} + \tilde{I}^2 - s\tilde{I} \sum_k \epsilon_{ijk} ) \Bigr),
\end{equation}
and using Eq. \eqref{eq:sigma} we obtain
\begin{equation}
	r_{ij} = -({\mathbf M}^{(i)}\times {\mathbf M}^{(j)}) \cdot {\mathbf M}^{(k)} \frac{  3 \tilde{P}^2 \tilde{I}} {3 \tilde{I}^2 + 1-\tilde{P}^2},
\end{equation}
where $i\neq j \neq k$ and we emphasize that the magnetization is assumed mutually orthogonal, so the vector triple product is only necessary to produce the correct sign. As a function of ${\rm Im}(G_{\uparrow \downarrow})$ the ratio has a maximum
\begin{equation}\label{eq:r_peak_a}
	|r_{ij}|  = \sqrt{\frac{ 3 }{1-\tilde{P}^2}} \tilde{P}^2 =\frac{\sqrt{3}}{2} P^2
	\sqrt{\frac{G^2}{(G + 4 {\rm Re}(G_{\uparrow \downarrow}))(G + 4 {\rm Re}(G_{\uparrow \downarrow})-GP^2)}}
\end{equation}
for
\begin{equation}
	 {\rm Im}(G_{\uparrow \downarrow})= \pm \frac{1}{2\sqrt{3}}\sqrt{(G+4{\rm Re}(G_{\uparrow \downarrow}) - G P^2)(G + 4{\rm Re}(G_{\uparrow \downarrow}))}.
\end{equation}
To maximize the ratio over the remaining parameters we choose $P=\pm 1$, ${\rm Re}(G_{\uparrow \downarrow}) = G/2$ to obtain
\begin{equation}
	|r_{ij}|  = \frac{1}{2\sqrt{2}}
\end{equation}
and
\begin{equation}
	 {\rm Im}(G_{\uparrow \downarrow})= \pm \frac{G}{\sqrt{2}},
\end{equation}
as noted in the main text.
\subsection{Minimal real mixing}
Let us next consider the setup with minimal real mixing conductance ${\rm Re}(G^{(i)}_{\uparrow \downarrow}) = G^{(i)}/2$ and arbitrary magnetization. We have
\begin{align}
	K_{\alpha \beta}^{(\Sigma)} &=  G^{(\Sigma)}(\delta_{\alpha \beta} +  \sum_{\gamma} \epsilon_{\alpha \beta \gamma} {\mathbf N}_\gamma),
\end{align}
where
\begin{equation}
	{\mathbf N} \equiv \frac{2}{G^{(\Sigma)}}\sum_i {\rm Im}(G^{(i)}_{\uparrow \downarrow}) {\mathbf M}^{(i)}
\end{equation}
is the \textit{precession vector}.
Now
\begin{align}
	[K^{(\Sigma)}]^{-1}_{\alpha \beta} &=  \frac{1}{G^{(\Sigma)}(1+ {\mathbf N} \cdot {\mathbf N})}
	(\delta_{\alpha \beta} +  {\mathbf N}_\alpha {\mathbf N}_\beta - \sum_\gamma \epsilon_{\alpha \beta \gamma} {\mathbf N}_\gamma),
\end{align}
and
\begin{equation}
	\Lambda_{ij} \equiv -G^{(i)} \delta_{ij} +   \frac{G^{(\Sigma)}}{1+ {\mathbf N} \cdot {\mathbf N}}  ( {\mathbf Q}^{(i)} \cdot {\mathbf Q}^{(j)}  +  ({\mathbf Q}^{(i)} \cdot {\mathbf N})( {\mathbf Q}^{(j)} \cdot {\mathbf N}) -  ({\mathbf Q}^{(i)} \times {\mathbf Q}^{(j)}) \cdot {\mathbf N}),
\end{equation}
where
\begin{equation}
	{\mathbf Q}^i \equiv \frac{G^{(i)} P^{(i)}}{G^{(\Sigma)}}  {\mathbf M}^{(i)}.
\end{equation}
%characterizes the current polarization at the connectors.

\subsubsection{Perturbative result: small imaginary mixing and polarization}
Let us obtain the perturbative formula for the ratio $r_{ij}$ to leading order in ${\rm Im}(G^{(i)}_{\uparrow \downarrow}) \sim {\mathbf N}$. To first order in ${\mathbf N}$ we have
\begin{align}
	\frac{G_{ij}+G_{ji}}{2} &= -G^{(i)} \delta_{ij} +   G^{(\Sigma)}  {\mathbf Q}^{(i)} \cdot {\mathbf Q}^{(j)}+\frac{(G^{(i)}  -   G^{(\Sigma)}  {\mathbf Q}^{(i)} \cdot {\mathbf Q}^{(\Sigma)} )( G^{(j)}  -   G^{(\Sigma)} {\mathbf Q}^{(\Sigma)} \cdot {\mathbf Q}^{(j)} )}{G^{(\Sigma)} (1-  {\mathbf Q}^{(\Sigma)} \cdot {\mathbf Q}^{(\Sigma)} )}
\end{align}
and
\begin{align}
	\frac{G_{ij} - G_{ji}}{2} &=    -G^{(\Sigma)}  ({\mathbf Q}^{(i)} \times {\mathbf Q}^{(j)}) \cdot {\mathbf N} \\
	&+\frac{(G^{(i)}  -   G^{(\Sigma)} ( {\mathbf Q}^{(i)} \cdot {\mathbf Q}^{(\Sigma)} ))   ({\mathbf Q}^{(\Sigma)} \times {\mathbf Q}^{(j)}) \cdot {\mathbf N} + ( G^{(j)}  -   G^{(\Sigma)} ( {\mathbf Q}^{(\Sigma)} \cdot {\mathbf Q}^{(j)} )) ({\mathbf Q}^{(i)} \times {\mathbf Q}^{(\Sigma)}) \cdot {\mathbf N}}{ 1-  {\mathbf Q}^{(\Sigma)} \cdot {\mathbf Q}^{(\Sigma)} }.
\end{align}
To simplify let us also expand to leading order in polarization $P^{(i)}\sim {\mathbf Q}^{(i)}$ to obtain
\begin{align}
	\frac{G_{ij}+G_{ji}}{2} &= -G^{(i)} \delta_{ij} +\frac{G^{(i)}G^{(j)} }{G^{(\Sigma)}}
\end{align}
and
\begin{align}
	\frac{G_{ij} - G_{ji}}{2} &= G^{(i)}    ({\mathbf Q}^{(\Sigma)} \times {\mathbf Q}^{(j)}) \cdot {\mathbf N} + G^{(j)}  ({\mathbf Q}^{(i)} \times {\mathbf Q}^{(\Sigma)}) \cdot {\mathbf N} -G^{(\Sigma)}  ({\mathbf Q}^{(i)} \times {\mathbf Q}^{(j)}) \cdot {\mathbf N}\\
	&= -\frac{G^{(1)} G^{(2)} G^{(3)}}{(G^{(\Sigma)})^3}    ({\mathbf M}^{(i)} \times {\mathbf M}^{(j)}) \cdot {\mathbf M}^{(k)} \sum_{l\neq m \neq n} P^{(l)}P^{(m)}{\rm Im}(G^{(n)}_{\uparrow \downarrow}),
\end{align}
where $i \neq j \neq k$. Using this we obtain
\begin{align}
	r_{ij} &= -\frac{G^{(k)}}{(G^{(\Sigma)})^2}    ({\mathbf M}^{(i)} \times {\mathbf M}^{(j)}) \cdot {\mathbf M}^{(k)} \sum_{l\neq m \neq n} P^{(l)}P^{(m)}{\rm Im}(G^{(n)}_{\uparrow \downarrow}),
\end{align}
as given in the main text.

\subsubsection{Singularity: antiparallel magnetization}
Next let us consider a particular limit for which we obtain perfect non-reciprocal transport $|r_{ij}|\rightarrow 1$. We still consider minimal real mixing conductance, and let all parameters be symmetric between the different connectors except the imaginary mixing which is zero for connector $3$: $G^{(i)}=G$, $P^{(i)}=P$, ${\rm Im}(G^{(1, 2)}_{\uparrow \downarrow}) = {\rm Im}(G_{\uparrow \downarrow})$, ${\rm Im}(G^{(3)}_{\uparrow \downarrow})=0$. We let ${\mathbf M}^{(1, 2)}$ be in the plane orthogonal to ${\mathbf M}^{(3)}$, and let $\theta$ be the angle between ${\mathbf M}^{(1)}$ and ${\mathbf M}^{(2)}$. Furthermore, let us consider the limit $\theta \rightarrow \pi$ so ${\mathbf M}^{(1)}$ and ${\mathbf M}^{(2)}$ are close to antiparallel, but keep
\begin{equation}
	x \equiv  \frac{2{\rm Im}(G_{\uparrow \downarrow})}{G} (\pi-\theta)
\end{equation}
fixed, which implies ${\rm Im}(G_{\uparrow \downarrow})\rightarrow \infty $. Now
\begin{equation}
    \Lambda_{ij} = -G \delta_{ij} + \frac{ G }{ 9+x^2}
	\begin{pmatrix}
		3 & -3 & x\\
		-3 & 3 & -x\\
		-x & x & 3
	\end{pmatrix}_{ij}
\end{equation}
and
\begin{align}
	G_{12}&=\frac{(1-x)^2 }{3(x^2+8 ) }G,
\end{align}
while $G_{21}(x) = G_{12}(-x)$, from which we obtain
\begin{equation}
	r_{21} = \frac{2x}{1+x^2}.
\end{equation}
For $x \pm 1$ we quench the current in one direction $G_{12(21)} = 0$ and obtain perfect non-reciprocal transport between terminal $1$ and $2$, $r_{21}=\pm1$.

\section{Setup B}

\begin{figure}[t]
    \centering
    \includegraphics[width=0.4\textwidth]{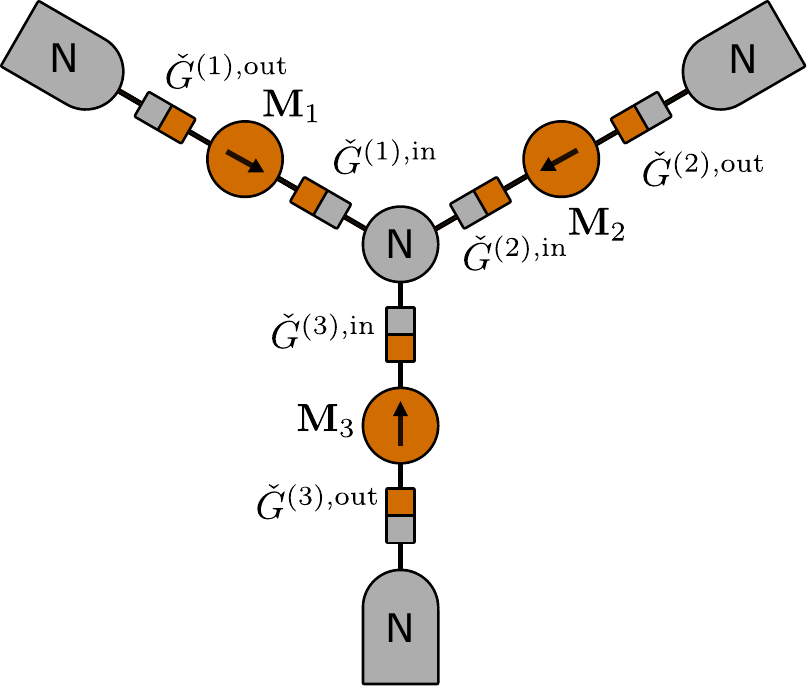}
    \caption{Setup B: Three NM leads (grey) are coupled to a central NM node (grey) through three different FM nodes (brown) with magnetization ${\mathbf M}^{(i)}$. Each "arm" contains two connectors, $\check{G}^{(i) \rm in}$ and $\check{G}^{(i) \rm out}$, coupling the FM node to the central NM node, and the corresponding NM lead respectively. }
    \label{fig:setup_b}
\end{figure}
Let us now consider the setup shown in Fig. \ref{fig:setup_b}. We denote the voltage of the central node by $\check{V}^N$, the lead voltages by $V^{(i)}$, the voltage of the magnetic nodes by $\check{V}_M^{(i)}$, and the current into the magnetic node $i$ from the central node by $\check{I}^{(i)}$. Current conservation along the magnetization in the magnetic node means we have
\begin{align}
	\check{\mathcal{P}}_s^{(i)}\check{I}^{(i)}\check{\mathcal{P}}_s^{(i)} &
	=\check{G}^{(i), {\rm in}}_{ss} \check{\mathcal{P}}_s^{(i)} (
	\check{V}^N-\check{V}_M^{(i)}) \check{\mathcal{P}}_s^{(i)}=\check{G}^{(i), {\rm out}}_{ss} \check{\mathcal{P}}_s^{(i)} (
	\check{V}_M^{(i)}-V^{(i)}) \check{\mathcal{P}}_s^{(i)},
\end{align}
which we solve for $ \check{\mathcal{P}}_s^{(i)} \check{V}_M^{(i)} \check{\mathcal{P}}_s^{(i)}$ to obtain

\begin{align}
	\check{\mathcal{P}}_s^{(i)}\check{I}^{(i)}\check{\mathcal{P}}_s^{(i)} &= \frac{\check{G}^{(i), {\rm out}}_{ss} \check{G}^{(i), {\rm in}}_{ss}}{\check{G}^{(i), {\rm out}}_{ss} +\check{G}^{(i), {\rm in}}_{ss}} \check{\mathcal{P}}_s^{(i)} (
	V^{(i)}-\check{V}^N) \check{\mathcal{P}}_s^{(i)}.
\end{align}
Because $\check{\mathcal{P}}_s^{(i)} V^{(i)} \check{\mathcal{P}}_t^{(i)} = \check{\mathcal{P}}_s^{(i)} \check{V}^{(i)}_M\check{\mathcal{P}}_t^{(i)}=0$ for $s \neq t$, we can write
\begin{align}
	\check{\mathcal{P}}_s^{(i)}\check{I}^{(i)}\check{\mathcal{P}}_t^{(i)} &= \check{G}^{(i), {\rm in}}_{st} \check{\mathcal{P}}_s^{(i)} (\check{V}^N-
	\check{V}_M^{(i)}) \check{\mathcal{P}}_t^{(i)}= \check{G}^{(i), {\rm in}}_{st} \check{\mathcal{P}}_s^{(i)} (\check{V}^N-
	V^{(i)}) \check{\mathcal{P}}_t^{(i)}.
\end{align}
And the full matrix current going into each magnetic node can be written
\begin{equation}\label{eq:i_setup_b}
	\check{I}^{(i)} = \sum_{st} \check{G}^{(i), {\rm eff}}_{st} \check{\mathcal{P}}_s^{(i)} (\check{V}^N -
	V^{(i)}) \check{\mathcal{P}}_t^{(i)}
\end{equation}
where $\check{G}^{(i), {\rm eff}}_{st} = \check{G}^{(i), {\rm in}}_{st} $ for $s=t$, while the diagonal conductance is obtained from ohms law $\check{G}^{(i), {\rm eff}}_{ss} = \check{G}^{(i), {\rm in}}_{ss}\check{G}^{(i), {\rm out}}_{ss} / (\check{G}^{(i), {\rm in}}_{ss}+\check{G}^{(i), {\rm out}}_{ss})$. Because Eq. \eqref{eq:i_setup_b} corresponds exactly to \eqref{eq:i_setup_a} with $\check{G}^{(i)} \rightarrow \check{G}^{(i), {\rm eff}}$, the expressions for the conductance matrix in setup A carries over directly to setup B, provided $\check{G}^{(i)} \rightarrow \check{G}^{(i), {\rm eff}}$.

For a concrete application, let us consider a symmetric setup ($\check{G}^{(i)\rm in} = \check{G}^{\rm in}$,  $\check{G}^{(i)\rm out} = \check{G}^{\rm out}$), with mutually orthogonal magnetization, and where $\check{G}^{\rm in} = \check{G}^{\rm out} \equiv \check{G}$. Now
\begin{equation}
	\check{G}^{\rm eff} \equiv
	\begin{pmatrix}
		\frac{1}{2}G_{\uparrow} & G_{\uparrow \downarrow}\\
		G_{\uparrow \downarrow}^* & \frac{1}{2} G_{ \downarrow}
	\end{pmatrix},
\end{equation}
which means $P^{\rm eff}=P$ and $G^{\rm eff} = G/2$. We note that the restriction on the real mixing conductance is still ${\rm Re}(G_{\uparrow \downarrow}) \geq G/2$ and not ${\rm Re}(G_{\uparrow \downarrow}) \geq G^{\rm eff}/2 = G/4$. By using Eq. \eqref{eq:r_peak_a} we obtain the maximum value of $|r_{ij}|$ as a function of ${\rm Im}(G_{\uparrow \downarrow})$
\begin{equation}
	|r_{ij}| =\frac{\sqrt{3}}{2 \sqrt{2}} P^2
	\sqrt{\frac{G^2}{(G + 8 {\rm Re}(G_{\uparrow \downarrow}))(G + 8 {\rm Re}(G_{\uparrow \downarrow})-GP^2)}}.
\end{equation}
For $P=1$ and ${\rm Re}(G_{\uparrow \downarrow}) = G/2$ we obtain
\begin{equation}
	|r_{ij}| =\frac{\sqrt{3}}{4 \sqrt{5} }
\end{equation}
as noted in the main text.

\subsubsection{Extension of setup B}
\begin{figure}[t]
    \centering
    \includegraphics[width=0.8\textwidth]{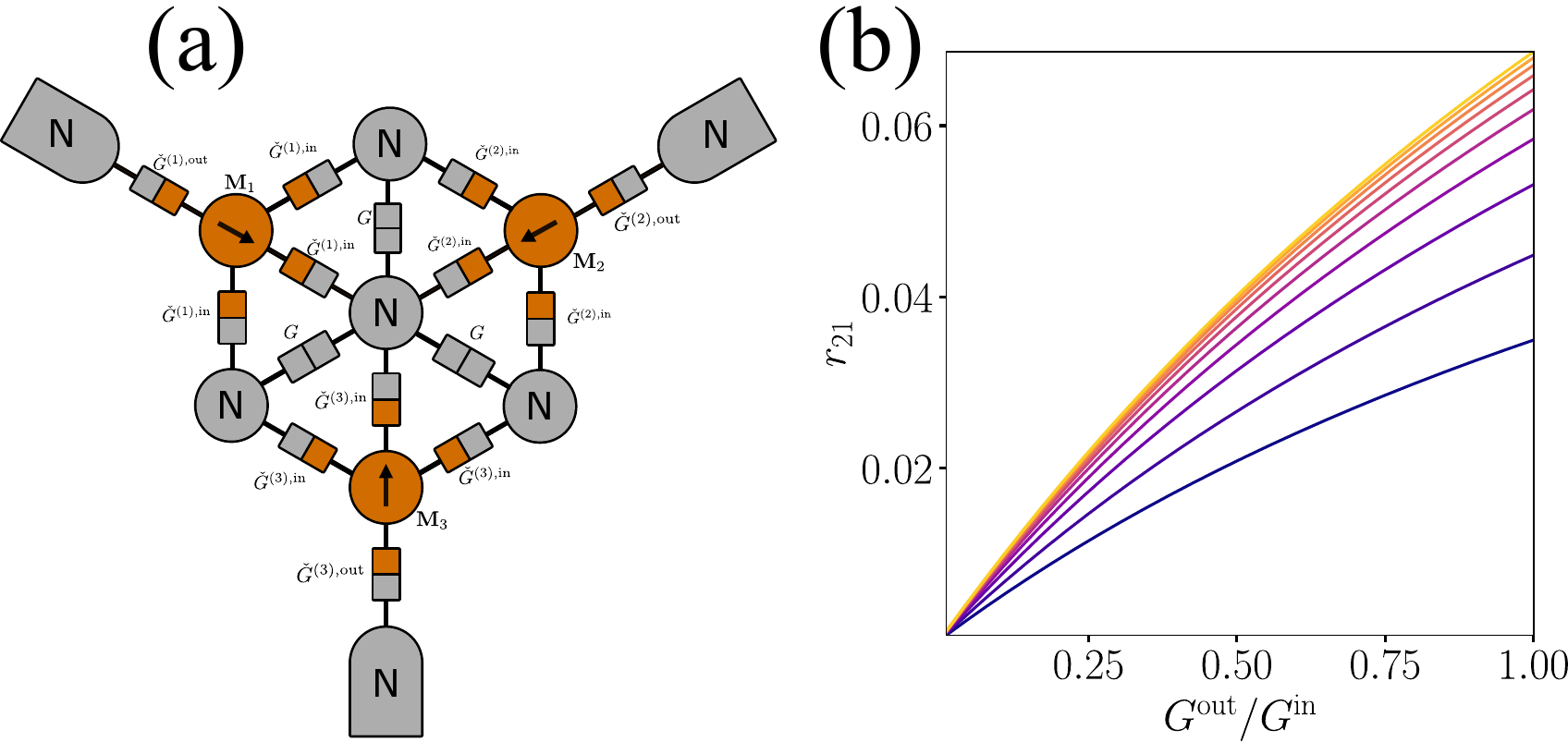}
    \caption{Extension of setup B: (a) we replaced the NM node in Fig \ref{fig:setup_b} with $4$ different NM nodes coupled by connectors with conductance $G$. (b) $r_{21}$ vs $G^{\rm out}/ G^{\rm in}$ for: different $G/G^{\rm in}$ linearly spaced in $[0.1, 10]$ (dark to light), orthogonal magnetization, symmetric setup $\check{G}^{(i) \rm in} = \check{G}^{\rm in}$, $\check{G}^{(i) \rm out} = \check{G}^{\rm out}$, $P^{\rm in} = P^{\rm out} = 0.9$, ${\rm Im}G^{\rm in}_{\uparrow \downarrow} =G^{\rm in}$, ${\rm Re}G^{\rm in}_{\uparrow \downarrow} = G^{\rm in}/2$. The ratio tends to zero for small $G^{\rm out}/ G^{\rm in}$ as with the more simplistic model in Fig \ref{fig:setup_b}.}
    \label{fig:setup_b_extension}
\end{figure}
The correspondence between setup $A$ and $B$ implies that setup $B$ does not support a finite ratio $r_{ij}$ in the limit $G_{\rm out} / G_{\rm in} \rightarrow 0$. To test whether this is an artifact of an oversimplified model we extended setup $B$ with extra nodes and connectors as shown in Fig \ref{fig:setup_b_extension} (a). The extended version of setup $B$ also gives $r_{ij} \rightarrow 0$ for $G_{\rm out} / G_{\rm in} \rightarrow 0$, as show in Fig \ref{fig:setup_b_extension} (b), which was obtained numerically~\cite{samuelsenCodeGenerateFigures2026}.

\section{Setup C}

\begin{figure}[t]
    \centering
    \includegraphics[width=0.7\textwidth]{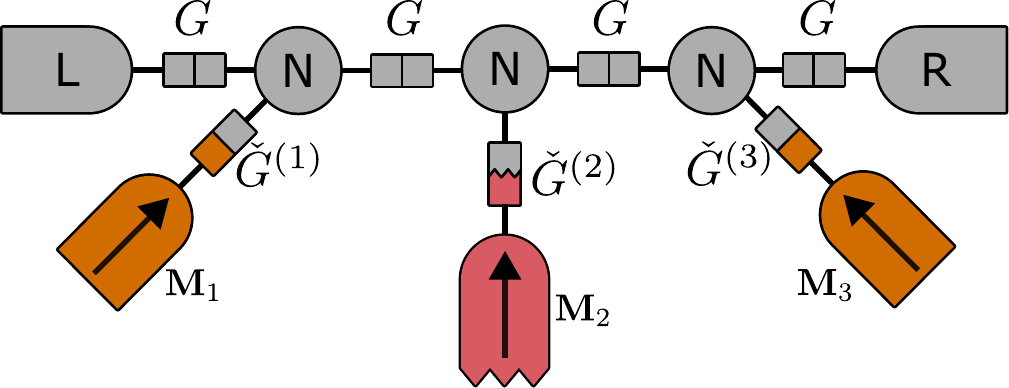}
    \caption{Setup C: Two NM terminals (grey) $L$ and $R$ are coupled through three NM nodes and 4 connectors (grey) with conductance $G$. Each NM node is also coupled to a seperate FM terminal with magnetization ${\mathbf M}^{(i)}$ through a connector $\check{G}^{(i)}$. The edge nodes are coupled to conducting FM terminals (brown), while the central node is coupled to an insulating terminal (pink).}
    \label{fig:setup_c}
\end{figure}
Let us finally consider the setup shown in Fig \ref{fig:setup_c}. We focus on the transconductance between the left and right NM terminals with voltages $V^L, V^R$ and assume the FM lead are grounded. We denote the voltages of the NM nodes by $\check{V}^{(i)}$. Current conservation at each NM gives us
\begin{align}
	&\sum_{st}  (G+\check{G}^{(1)}_{st})\check{\mathcal{P}}^{(1)}_s \check{V}^{(1)} \check{\mathcal{P}}^{(1)}_t - \frac{G}{2} \check{V}^{(2)}-\frac{G}{2} V^L =0,\\
	&\sum_{st}  (G+\check{G}^{(2)}_{st})\check{\mathcal{P}}^{(2)}_s \check{V}^{(2)} \check{\mathcal{P}}^{(2)}_t - \frac{G}{2} \check{V}^{(1)}-\frac{G}{2} \check{V}^{(3)} =0,\\
	&\sum_{st}  (G+\check{G}^{(3)}_{st})\check{\mathcal{P}}^{(3)}_s \check{V}^{(3)} \check{\mathcal{P}}^{(3)}_t - \frac{G}{2} \check{V}^{(2)}-\frac{G}{2} V^R =0.
\end{align}
We use the second equation to eliminate $\check{V}_2$
\begin{align}
	&\sum_{st}  \Bigl[(G+\check{G}^{(1)}_{st})\check{\mathcal{P}}^{(1)}_s \check{V}^{(1)} \check{\mathcal{P}}^{(1)}_t - \frac{G^2}{4} \check{\mathcal{P}}^{(2)}_s  \frac{\check{V}^{(1)}+ \check{V}^{(3)}}{G+\check{G}^{(2)}_{st} }\check{\mathcal{P}}^{(2)}_t\Bigr]=\frac{G}{2} V^L,\\
	&\sum_{st}  \Bigl[(G+\check{G}^{(3)}_{st})\check{\mathcal{P}}^{(3)}_s \check{V}^{(3)} \check{\mathcal{P}}^{(3)}_t -\frac{G^2}{4}\check{\mathcal{P}}^{(2)}_s  \frac{\check{V}^{(1)}+ \check{V}^{(3)}}{G+\check{G}^{(2)}_{st} }\check{\mathcal{P}}^{(2)}_t\Bigr] =\frac{G}{2} V^R.
\end{align}
Let us project the equations on the basis of Pauli matrices
\begin{align}
	&\sum_\beta \Bigl[ L^{(1)}_{\alpha \beta} \bar{V}_\beta^{(1)} - M_{\alpha \beta} (\bar{V}_\beta^{(1)} + \bar{V}_\beta^{(3)})\Bigr]=\delta_{i0} G V_L \label{eq:first} \\
	&\sum_\beta \Bigl[ L^{(3)}_{\alpha \beta} \bar{V}_\beta^{(3)} - M_{\alpha \beta} (\bar{V}_\beta^{(1)} + \bar{V}_\beta^{(3)})\Bigr]=\delta_{i0} G V_R \label{eq:second},
\end{align}
where we defined 4 component vector $\bar{V} = (V, {\mathbf V})$ and the $4\times 4$ matrices
\begin{align}
	&L^{(i)}_{ab} \equiv \sum_{st}  (G+\check{G}^{(i)}_{st})\tr(\check{\sigma}_{a}\check{\mathcal{P}}^{(i)}_s \check{\sigma}_{b} \check{\mathcal{P}}^{(i)}_t)\\
	&M_{ab} \equiv  \sum_{st}\frac{G^2}{4}  \frac{\tr(\check{\sigma}_{a} \check{\mathcal{P}}^{(2)}_s\check{\sigma}_{b}\check{\mathcal{P}}^{(2)}_t )}{G+\check{G}^{(2)}_{st} }\label{eq:M},
\end{align}
and $\check{\sigma}_0 \equiv 1$. Let us obtain the $G_{LR}$ component of the conductance matrix. We set $V_L = 0$ and solve for $I_L = GV^{(1)}$. We obtain
\begin{align}
	& I_L =  G^2 \Bigl[L^{(3)} M^{-1} L^{(1)}  - L^{(3)}   - L^{(1)}  \Bigr]^{-1}_{00} V_R \equiv G_{LR} V_R.
\end{align}
Let us consider the limit where $G$ that is small compared to the conductance of the connectors to the FM leads. Concretely we assume $G/|\check{G}_{ij}^{(1, 3)}| \ll 1 $. Now we have
\begin{align}
	& G_{LR} =  G^2 \Bigl[L^{(3)} M^{-1} L^{(1)}\Bigr]^{-1}_{00} =G^2 \Bigl[[L^{(1)}]^{-1} M [L^{(3)}]^{-1} \Bigr]_{00}.
\end{align}
Where we neglect the $G$ dependence in $L^{(1, 3)}$. Explicitely, for $\alpha, \beta > 0 $ we have
\begin{align}
	L^{(i)}_{0 0} &= G^{(i)},\\
	L^{(i)}_{\alpha 0} &= K^{(i)}_{0 \alpha } =G^{(i)}P^{(i)} {\mathbf M}_\alpha^{(i)},\\
	L^{(i)}_{\alpha \beta} &=    2{\rm Re}(G^{(i)}_{\uparrow \downarrow}) \delta_{\alpha \beta}+(G^{(i)} - 2{\rm Re}(G^{(i)}_{\uparrow \downarrow})) {\mathbf M}^{(i)}_\alpha {\mathbf M}^{(i)}_\beta +2 {\rm Im}(G^{(i)}_{\uparrow \downarrow})\sum_\gamma  \epsilon_{\alpha \beta \gamma} {\mathbf M}_\alpha^{(i)}
\end{align}
It is convenient to introduce orthonormal $3 \times 3$ rotation matrices $R^{(i)}$ such that
\begin{equation}
	{\mathbf M}^{(i)}_\alpha =  \sum_{\beta} R^{(i)}_{\alpha \beta} \delta_{\beta 1}.
\end{equation}
Let us "extend" it to a $4 \times 4$ matrix
\begin{equation}
	\bar{R}^{(i)} =
	\begin{pmatrix}
		1 & \mathbf{0}^T\\
		 \mathbf{0} & R^{(i)}
	\end{pmatrix},
\end{equation}
in order to write
\begin{equation}
	L^{(i)} = \bar{R}^{(i)}\bar{L}^{(i)}[\bar{R}^{(i)}]^T,
\end{equation}
where
\begin{equation}
	\bar{L}^{(i)} =
	\begin{pmatrix}
	    G^{(i)} & G^{(i)} P^{(i)} & 0 & 0\\
		G^{(i)} P^{(i)} & G^{(i)} & 0 & 0\\
		0 & 0 &  2{\rm Re}(G^{(i)}_{\uparrow \downarrow}) & 2 {\rm Im}(G^{(i)}_{\uparrow \downarrow})\\
		0 & 0 & -2 {\rm Im}(G^{(i)}_{\uparrow \downarrow}) &  2{\rm Re}(G^{(i)}_{\uparrow \downarrow})
	\end{pmatrix}
\end{equation}
is block diagonal. After inverting the top left block of $\bar{L}^{(i)}$ we obtain
\begin{align}
	 G_{LR} &=  G^2 \Bigl[[\bar{R}^{(1)}\bar{L}^{(1)}[\bar{R}^{(1)}]^T]^{-1} M [\bar{R}^{(3)}\bar{L}^{(3)}[\bar{R}^{(3)}]^T]^{-1} \Bigr]_{00}\\
		&= G^2 \Bigl[[\bar{L}^{(1)}]^{-1}[\bar{R}^{(1)}]^T M \bar{R}^{(3)}[\bar{L}^{(3)}]^{-1} \Bigr]_{00}\\
		&= \frac{G^2(M_{00} -P^{(1)} [[\bar{R}^{(1)}]^T M ]_{10} -P^{(3)} [ M \bar{R}^{(3)}]_{01} + P^{(1)}P^{(3)}[[\bar{R}^{(1)}]^T M \bar{R}^{(3)}]_{11}) }{G^{(1)}G^{(3)}(1- (P^{(1)})^2)(1- (P^{(3)})^2)}\\
		&= \frac{G^2(M_{00} -P^{(1)} \sum_{\alpha}{\mathbf M}^{(1)}_\alpha M_{\alpha 0} -P^{(3)} \sum_{\alpha} M_{0\alpha} {\mathbf M}^{(3)}_\alpha + P^{(1)}P^{(3)}\sum_{\alpha \beta}{\mathbf M}^{(1)}_\alpha M_{\alpha \beta} {\mathbf M}^{(3)}_\beta) }{G^{(1)}G^{(3)}(1- (P^{(1)})^2)(1- (P^{(3)})^2)}\\
\end{align}
By using Eq. \eqref{eq:M} and the fact that the second interface is insulating $\check{G}^{(2)}_{ss}=0$ to obtain
\begin{align}
	 G_{LR} &= \frac{(G)^3 }{2G^{(1)}G^{(3)}(1- (P^{(1)})^2)(1- (P^{(3)})^2)}\Bigl(1+P^{(1)} P^{(3)} {\rm Re}( \frac{G}{G + G^{(2)}_{\uparrow \downarrow}}) {\mathbf M}^{(1)} \cdot {\mathbf M}^{(3)}\\
		& +P^{(1)} P^{(3)} {\rm Re}(\frac{G^{(2)}_{\uparrow \downarrow}}{G + G^{(2)}_{\uparrow \downarrow}}) ({\mathbf M}^{(1)} \cdot {\mathbf M}^{(2)})({\mathbf M}^{(2)} \cdot {\mathbf M}^{(3)}) -P^{(1)} P^{(3)} {\rm Im}( \frac{G}{G + G^{(2)}_{\uparrow \downarrow}})  ({\mathbf M}^{(1)} \times {\mathbf M}^{(2)}) \cdot {\mathbf M}^{(3)} \Bigr).
\end{align}
We obtain $G_{RL}$ from permuting $1\leftrightarrow 3$, which leads to
\begin{align}
	 r_{LR} &= \frac{ -P^{(1)} P^{(3)} {\rm Im}( \frac{G}{G + G^{(2)}_{\uparrow \downarrow}})  ({\mathbf M}^{(1)} \times {\mathbf M}^{(2)}) \cdot {\mathbf M}^{(3)}}{1+P^{(1)} P^{(3)} {\rm Re}( \frac{G}{G + G^{(2)}_{\uparrow \downarrow}}) {\mathbf M}^{(1)} \cdot {\mathbf M}^{(3)} +P^{(1)} P^{(3)} {\rm Re}(\frac{G^{(2)}_{\uparrow \downarrow}}{G + G^{(2)}_{\uparrow \downarrow}}) ({\mathbf M}^{(1)} \cdot {\mathbf M}^{(2)})({\mathbf M}^{(2)} \cdot {\mathbf M}^{(3)})}.
\end{align}
\subsubsection{Perturbation: small polarization and imaginary mixing}
For $P^{(1, 3)}\ll1$ and ${\rm Im}( G^{(2)}_{\uparrow \downarrow})/G \ll 1$ we have
\begin{align}
	 r_{LR} &= \frac{G P^{(1)} P^{(3)} {\rm Im}(G^{(2)}_{\uparrow \downarrow}) }{(G + {\rm Re}(G^{(2)}_{\uparrow \downarrow}))^2 } ({\mathbf M}^{(1)} \times {\mathbf M}^{(2)}) \cdot {\mathbf M}^{(3)}.
\end{align}

\subsubsection{Orthogonal magnetization}
With mutually orthogonal magnetization vectors we have
\begin{align}
	 |r_{LR}| &= \frac{G |P^{(1)} P^{(3)} {\rm Im}(G^{(2)}_{\uparrow \downarrow})|}{(G + {\rm Re}(G^{(2)}_{\uparrow \downarrow}))^2 +{\rm Im}(G^{(2)}_{\uparrow \downarrow})^2}.
\end{align}
For ${\rm Re}(G^{(2)}_{\uparrow \downarrow})=0$ the function has a maximum
\begin{align}
	 |r_{LR}| &= \frac{P^{(1)} P^{(3)}}{2}
\end{align}
for ${\rm Im}(G^{(2)}_{\uparrow \downarrow})=G$.

\bibliography{Supplement}